\documentclass[11pt]{amsart}

\usepackage[margin=1in]{geometry}
\usepackage{amsmath,amssymb,amsthm,mathtools}
\usepackage{mathptmx}
\usepackage[T1]{fontenc}
\usepackage{enumitem}
\usepackage{booktabs}
\usepackage[colorlinks=true,linkcolor=blue,citecolor=blue,urlcolor=blue]{hyperref}

\numberwithin{equation}{section}
\newtheorem{theorem}{Theorem}[section]

\newtheorem{corollary}[theorem]{Corollary}
\theoremstyle{definition}
\newtheorem{definition}[theorem]{Definition}

\theoremstyle{remark}
\newtheorem{remark}[theorem]{Remark}

\newcommand{\N}{\mathbb{N}}
\newcommand{\Q}{\mathbb{Q}}
\newcommand{\R}{\mathbb{R}}
\newcommand{\Z}{\mathbb{Z}}

\renewcommand{\P}{\mathbb{P}}
\newcommand{\eps}{\varepsilon}
\newcommand{\cC}{\mathcal{C}}
\newcommand{\Pois}{\operatorname{Pois}}

\title[Robustness ranges of weakly reversible completions]{How far does absolute concentration robustness survive weak reverse reactions?}

\author{Sibo Peng}
\address{Huazhong University of Science and Technology, Wuhan 430074, Hubei, China}
\email{kuhaizhongdebailanren@gmail.com}

\author{Chen Deng}
\address{Huazhong University of Science and Technology, Wuhan 430074, Hubei, China}
\email{sunnyorange.andrew@gmail.com}

\author{Yuntao Zou}
\address{Huazhong University of Science and Technology, Wuhan 430074, Hubei, China}
\email{zouyuntao@hust.edu.cn}

\author{Ruixuan Li}
\address{Huazhong University of Science and Technology, Wuhan 430074, Hubei, China}
\email{rxli@hust.edu.cn}

\date{\today}


\begin{document}

\begin{abstract}
A mass-action system has absolute concentration robustness (ACR) in a species if that species takes the same value at every positive steady state. The structural mechanism of Shinar and Feinberg needs irreversible reactions, and in previous work we showed that no weakly reversible network has nontrivial ACR. We therefore give every irreversible reaction of an ACR network a reverse reaction with rate constant $\eps$ times a fixed positive number, and ask over which range of conserved totals the robust species stays within a prescribed relative tolerance $\delta$ of its former value, as $\eps\to0$.

For the minimal Shinar--Feinberg network $B\to A$, $A+B\to2B$ the steady state is unique in each compatibility class, and the tolerance band holds exactly for totals in an explicit interval whose upper end is asymptotic to $\delta\kappa_1/(\eps\mu_2)$. The $1/\eps$ law is not general. In a deficiency-one network that meets the Shinar--Feinberg criterion, the completion has positive steady states outside the band at every fixed total once $\eps$ is small; along a ray of totals in another network, every steady state stays in the band for all totals. What is general is the form of the law: along a fixed ray, whenever the first total at which the band fails is finite and diverges as $\eps\to0$, it is asymptotic to $K\eps^{-\gamma}$ with $\gamma$ a positive rational number, and every positive rational exponent is realized by an explicit deficiency-one family. For the Shinar--Feinberg model of the EnvZ--OmpR osmoregulatory system with fixed rate constants we prove uniqueness of steady states in every compatibility class and compute the leading coefficient of the $1/\eps$ law along a ray. For the stochastic model of the minimal network at fixed volume, the reverse rates that keep a fixed probability of the band range from $\exp[-T\log T+O(T)]$ to order $1/T$, where $T$ is the total copy number.
\end{abstract}

\maketitle

\section{Introduction}\label{sec:intro}

A mass-action system has \emph{absolute concentration robustness} (ACR) in a species $X_i$ if it has a positive steady state and $x_i$ takes the same value $a^*$ at all of them \cite{SF10}. The robustness is nontrivial when $X_i$ appears in a conservation law, so that $a^*$ does not depend on the size of a conserved pool that contains $X_i$. Shinar and Feinberg gave a structural sufficient condition: a deficiency-one network with a positive steady state and two nonterminal complexes that differ only in $X_i$ has ACR in $X_i$ \cite{SF10}. The EnvZ--OmpR osmoregulatory system is the standard biological example \cite{BG03,SF10}.

Nonterminal complexes exist only in networks that are not weakly reversible. In a previous paper we showed that this is unavoidable: a weakly reversible mass-action system has no nontrivial ACR, for any rate constants \cite{PDZ2}. More precisely, if $e_i$ is not in the stoichiometric subspace, then over the positive steady states of a weakly reversible system $x_i$ takes values arbitrarily close to $0$ and arbitrarily large. In chemistry every elementary step has a reverse reaction, so exact ACR is a property of models in which slow reverse steps have been deleted. The question we study here is quantitative: if the reverse steps are restored with small rate constants, over which range of conserved totals does the robustness survive to a given precision?

\subsection*{Setting}
We fix a network with nontrivial ACR value $a^*$ in $X_i$, and give each reaction without a reverse a reverse reaction with rate constant $\eps\mu_r$, where $\mu_r>0$ is fixed. The completed network is weakly reversible and has the same complexes, linkage classes, stoichiometric subspace and deficiency. For a tolerance $0<\delta<1$ we say that a total is \emph{admissible} if every positive steady state with that total has $x_i\in[(1-\delta)a^*,(1+\delta)a^*]$. Along a ray of totals $\lambda c_0$ started at $\lambda_1$, the \emph{window} $\Lambda_\delta(\eps)$ is the supremum of $\Lambda$ such that all totals $\lambda c_0$ with $\lambda_1\le\lambda\le\Lambda$ are admissible (Definition~\ref{def:window}). By \cite{PDZ2}, admissibility fails at some totals for every $\eps>0$; it need not fail along a given ray.

\subsection*{Results}
\begin{enumerate}[leftmargin=2em]
\item \emph{The minimal network} (Theorem~\ref{thm:minimal}). For $B\rightleftarrows A$, $A+B\rightleftarrows 2B$ with forward rate constants $\kappa_1,\kappa_2$ and reverse rate constants $\eps\mu_1,\eps\mu_2$, every compatibility class has exactly one positive steady state, $a$ increases strictly with the total $T$, and the admissible totals form an explicit interval $[T_-,T_+]$ with $T_+\sim\delta\kappa_1/(\eps\mu_2)$ and $T_-=(1-\delta)a^*+O(\eps)$.
\item \emph{An error identity} (Theorem~\ref{thm:identity}). Under the Shinar--Feinberg hypotheses, every positive steady state $z$ of the completion satisfies $z_i^k-(a^*)^k=\eps\sum_y\gamma_y z^{y-u}$ for constants $\gamma_y$ determined by the network, where $u$ and $u+ke_i$ are the two nonterminal complexes. Polynomial control of the monomials $z^{y-u}$ gives a window of order at least $\eps^{-1/m}$.
\item \emph{Two obstructions} (Theorems~\ref{thm:extra} and~\ref{thm:infinite}). A deficiency-one network that meets the Shinar--Feinberg criterion acquires, after completion, positive steady states with $x_i\to0$ and with $x_i$ bounded away from $a^*$ at every fixed total once $\eps$ is small. In another network, a binding reaction absorbs the growing totals, and along a ray every steady state stays in the band for all totals and all $\eps>0$.
\item \emph{Rational exponents} (Theorems~\ref{thm:rational} and~\ref{thm:realize}). For any mass-action network whose rate constants depend polynomially on $\eps$, the type of the window on a fixed ray is eventually constant, and a finite window that diverges satisfies $\Lambda_\delta(\eps)\sim K\eps^{-\gamma}$ with $\gamma\in\Q_{>0}$. Every positive rational $m/k$ occurs, in the deficiency-one family $kB\to kA$, $kA+kB\to2kB$, $A+mY\rightleftarrows C$.
\item \emph{EnvZ--OmpR} (Theorem~\ref{thm:envz}). For the Shinar--Feinberg model with fixed rate constants, every positive compatibility class of the completion has exactly one positive steady state, and along $(X_{\rm tot},Y_{\rm tot})=\lambda(1,10)$ the $10\%$ window satisfies $\eps\Lambda_{0.1}(\eps)\to189/12140$.
\item \emph{The stochastic model} (Theorem~\ref{thm:stochastic}). For the minimal network at fixed volume and total copy number $T$, the reverse rates at which the stationary probability of the band exceeds a fixed level range from order $1/C_T$, with $\log C_T=T\log T+O(T)$, to order $1/T$. At fixed $T$ the stationary mass concentrates on the extinct state as $\eps\to0$.
\end{enumerate}

Item~3 shows that no general statement of the form ``the window grows as a power of $1/\eps$'' can hold, and item~4 shows what remains true. The obstruction in Theorem~\ref{thm:extra} uses steady states that are not stable; in that network the steady state with $x_i=a^*$ is already a saddle at $\eps=0$ (Remark~\ref{rem:saddle}). Whether the error is $O(\eps)$ at stable steady states is open. The infinite window of Theorem~\ref{thm:infinite} is an instance of the asymptotic robustness studied by Hong, Rojas La Luz and Craciun \cite{HRC25}, who consider outputs that approach a limit as an input concentration grows at fixed rate constants.

\subsection*{Related work}
Shinar and Feinberg discussed approximate robustness of networks that contain an ACR core \cite{SF10,SF11}. Sensitivities of steady states to conserved totals were studied in \cite{SAF09}, and the response of ACR systems to dynamic disturbances in \cite{CGK20}. Johnston, M\"uller and Pantea parametrize positive steady states by network translation and treat EnvZ--OmpR \cite{JMP19}. For stochastic models, Anderson, Enciso and Johnston proved extinction for a class of conservative ACR networks \cite{AEJ14}, and the behaviour before extinction was analysed in \cite{Enc16,ACK17}. Here the completed chain is finite and irreducible on each class, and we separate the stationary mass of the extinct state from the conditional law of the active states.

\subsection*{Organization}
Section~\ref{sec:setting} sets up completions and windows. Section~\ref{sec:minimal} treats the minimal network. Section~\ref{sec:general} proves the error identity and gives the two obstructions. Section~\ref{sec:exponents} proves the rational exponent theorem and the realization result. Section~\ref{sec:envz} treats EnvZ--OmpR and Section~\ref{sec:stochastic} the stochastic model. Section~\ref{sec:remarks} lists exact computations and open problems.
\section{Completions and windows}\label{sec:setting}

\subsection{Networks}
A reaction network on species $X_1,\dots,X_n$ is a finite directed graph whose vertices, the complexes, are vectors $y\in\Z_{\ge0}^n$; an edge $y\to y'$ is a reaction. A mass-action system assigns a rate constant $\kappa_{y\to y'}>0$ to each reaction and has the dynamics
\[
\dot x=\sum_{y\to y'}\kappa_{y\to y'}\,x^{y}\,(y'-y),\qquad x^y=\prod_j x_j^{y_j}.
\]
The stoichiometric subspace is $S=\operatorname{span}\{y'-y\}$. We fix a matrix $W$ of full row rank whose rows span $S^\perp$, and write $P_c=\{x\in\R^n_{>0}:Wx=c\}$ for the positive compatibility class with total $c$. The linkage classes are the connected components of the reaction graph, and the strongly connected components are its strong components. A strong component is \emph{terminal} if no reaction leaves it, and a complex is \emph{nonterminal} if its strong component is not terminal. The network is \emph{weakly reversible} if every strong component is terminal, equivalently if every reaction lies on a directed cycle. The deficiency is $\delta_{\rm def}=N-\ell-\dim S$, where $N$ is the number of complexes and $\ell$ the number of linkage classes.

Let $Y$ be the $n\times N$ matrix with columns the complexes and $A_\kappa$ the $N\times N$ matrix with $(A_\kappa)_{y'y}=\kappa_{y\to y'}$ for $y\ne y'$ and $(A_\kappa)_{yy}=-\sum_{y'}\kappa_{y\to y'}$. With $\Psi(x)=(x^y)_y$, the dynamics is $\dot x=YA_\kappa\Psi(x)$. Let $I\subset\R^N$ be the space of vectors whose entries sum to zero on each linkage class. Then $A_\kappa\R^N\subset I$, $YI=S$, and $\dim(\ker Y\cap I)=\delta_{\rm def}$.

\subsection{ACR and completions}
\begin{definition}\label{def:acr}
The system has \emph{ACR in $X_i$ with value $a^*$} if it has a positive steady state and $x_i=a^*$ at every positive steady state. The ACR is \emph{nontrivial} if $e_i\notin S$.
\end{definition}

\begin{definition}\label{def:completion}
Fix $\mu_r>0$ for every reaction $r=(y\to y')$ whose reverse $y'\to y$ is not a reaction. For $\eps>0$, the \emph{completion} adds the reaction $y'\to y$ with rate constant $\eps\mu_r$ for each such $r$.
\end{definition}

The completion has the same complexes, linkage classes and stoichiometric subspace, hence the same deficiency and the same compatibility classes. It is weakly reversible. By the existence theorem of Boros \cite{Bor19}, every nonempty positive compatibility class of a weakly reversible mass-action system contains a positive steady state. We write $E_\eps(c)$ for the set of positive steady states of the completion in $P_c$, and $\cC=\{Wx:x\text{ a positive steady state of the original system}\}$ for the set of totals that carry a positive steady state at $\eps=0$.

\subsection{Windows}
Fix a system with nontrivial ACR in $X_i$ with value $a^*$, a tolerance $0<\delta<1$ and the band $J_\delta=[(1-\delta)a^*,(1+\delta)a^*]$. A total $c$ is \emph{admissible at $\eps$} if $z_i\in J_\delta$ for every $z\in E_\eps(c)$.

\begin{definition}\label{def:window}
Fix $c_0$ and $\lambda_1>0$ such that $\lambda c_0$ lies in the interior of $\cC$ for all $\lambda\ge\lambda_1$. If $\lambda_1c_0$ is not admissible at $\eps$, the ray has \emph{no window} at $\eps$. Otherwise
\[
\Lambda_\delta(\eps)=\sup\{\Lambda\ge\lambda_1:\ \lambda c_0\text{ is admissible at }\eps\text{ for all }\lambda\in[\lambda_1,\Lambda]\},
\]
and the window is \emph{finite} or \emph{infinite} according as $\Lambda_\delta(\eps)<\infty$ or $=\infty$.
\end{definition}

By \cite[Theorem~1.1]{PDZ2}, for each $\eps>0$ the values $z_i$, $z\in\bigcup_cE_\eps(c)$, have infimum $0$ and supremum $\infty$. Hence admissibility fails at some total. It may hold along a whole ray (Theorem~\ref{thm:infinite}), so \cite{PDZ2} does not by itself make windows finite. When the compatibility classes are indexed by a single total, as in Section~\ref{sec:minimal}, and $z_i$ is monotone in that total, \cite{PDZ2} does imply that the window is finite.
\section{The minimal network}\label{sec:minimal}

The minimal Shinar--Feinberg network is $B\to A$, $A+B\to2B$ with rate constants $\kappa_1,\kappa_2$. Its complexes $B$ and $A+B$ are nonterminal and differ only in $A$, the deficiency is $4-2-1=1$, and $a=a^*=\kappa_1/\kappa_2$ at every positive steady state. The total $T=a+b$ is conserved, and positive steady states exist exactly when $T>a^*$. We complete it with $A\to B$ (rate constant $\eps\mu_1$) and $2B\to A+B$ (rate constant $\eps\mu_2$).

\begin{theorem}\label{thm:minimal}
Let $\eps>0$, $0<\delta<1$ and $a_\pm=(1\pm\delta)a^*$. Every class $a+b=T>0$ contains exactly one positive steady state, and its $a$-coordinate increases strictly with $T$. The admissible totals form the interval $[T_-,T_+]$, where $T_\pm=a_\pm+b_\pm$ and
\begin{equation}\label{eq:bpm}
b_\pm=\frac{\pm\delta\kappa_1+\sqrt{\delta^2\kappa_1^2+4\eps^2\mu_1\mu_2a_\pm}}{2\eps\mu_2}.
\end{equation}
In particular $b_+-\delta\kappa_1/(\eps\mu_2)=\mu_1a_+/(\mu_2b_+)=O(\eps)$, so $T_+\sim\delta\kappa_1/(\eps\mu_2)$, and $b_-\le\eps\mu_1a_-/(\delta\kappa_1)$, so $T_-=(1-\delta)a^*+O(\eps)$. For a fixed starting point $T_1>a^*$ and all small $\eps$, the window along the total is $\Lambda_\delta(\eps)=T_+$.
\end{theorem}

\begin{proof}
The net production rate of $A$ is $\kappa_1b-\eps\mu_1a-\kappa_2ab+\eps\mu_2b^2$. It is linear in $a$, so the positive steady states are the points with
\begin{equation}\label{eq:aofb}
a=a(b)=\frac{b(\kappa_1+\eps\mu_2b)}{\eps\mu_1+\kappa_2b},\qquad a(b)-a^*=\frac{\eps\bigl(\mu_2b^2-\mu_1a(b)\bigr)}{\kappa_2b}.
\end{equation}
The derivative of $a(b)$ has numerator $\eps\kappa_1\mu_1+2\eps^2\mu_1\mu_2b+\eps\kappa_2\mu_2b^2>0$. Thus $a(b)$ and $T(b)=a(b)+b$ increase strictly from $0$ to $\infty$, which gives existence, uniqueness and monotonicity. Setting $a=a_\pm$ in $\kappa_1b-\eps\mu_1a-\kappa_2ab+\eps\mu_2b^2=0$ gives $\eps\mu_2b^2\mp\delta\kappa_1b-\eps\mu_1a_\pm=0$, whose positive roots are \eqref{eq:bpm}. For the upper root, $\eps\mu_2b_+^2-\delta\kappa_1b_+=\eps\mu_1a_+$ gives the expression for $b_+-\delta\kappa_1/(\eps\mu_2)$. For the lower root, $\delta\kappa_1b_-\le\eps\mu_1a_-$. Monotonicity of $a$ in $T$ turns the band into the interval $[T_-,T_+]$. If $T_1>a^*$ is fixed, then $T_-<T_1<T_+$ for small $\eps$, so the window is $T_+$.
\end{proof}

With $\kappa_1=\mu_1=\mu_2=1$, $\kappa_2=1/10$ and $\delta=1/10$, so that $a^*=10$, exact enclosures of \eqref{eq:bpm} give
\begin{center}
\begin{tabular}{@{}lll@{}}
\toprule
$\eps$ & $T_-$ & $T_+$\\
\midrule
$10^{-1}$ & $11.541381265\ldots$ & $14.854101966\ldots$\\
$10^{-2}$ & $9.830951894\ldots$ & $22$\\
$10^{-3}$ & $9.089919145\ldots$ & $111.109879265\ldots$\\
$10^{-4}$ & $9.008999919\ldots$ & $1011.010999879\ldots$\\
\bottomrule
\end{tabular}
\end{center}
At $\eps=10^{-1}$ the interval of admissible totals is still nonempty but lies above $a^*$.
\section{An error identity and two obstructions}\label{sec:general}

\subsection{The error identity}
We use the setting of the Shinar--Feinberg theorem \cite{SF10}: the original system has deficiency one and a positive steady state $x^*$, and two nonterminal complexes $u,v$ satisfy $v-u=ke_i$ with $k\in\N_{>0}$. Then $x_i=a^*:=x^*_i$ at every positive steady state. Write $A_\kappa=A_0+\eps A_1$ for the matrix of Section~\ref{sec:setting} of the completion, where $A_0$ belongs to the original system and $A_1$ to the added reverse reactions.

\begin{theorem}\label{thm:identity}
There are real constants $\gamma_y$, indexed by the complexes $y$ and depending only on the original rate constants, the $\mu_r$ and $x^*$, such that every positive steady state $z$ of the completion satisfies
\begin{equation}\label{eq:identity}
z_i^k-(a^*)^k=\eps\sum_y\gamma_y\,z^{y-u}.
\end{equation}
Consequently
\begin{equation}\label{eq:identitybound}
|z_i-a^*|\le\frac{\max_y|\gamma_y|}{(a^*)^{k-1}}\;\eps\sum_{y:\gamma_y\ne0}z^{y-u}.
\end{equation}
\end{theorem}

\begin{proof}
Let $N_0$ be the set of nonterminal complexes and $T_0$ the set of terminal ones, for the original network. No original reaction leads from $T_0$ to $N_0$, so $(A_0w)_{N_0}=A_{0,N_0N_0}w_{N_0}$ for every $w$. The matrix $A_{0,N_0N_0}$ is invertible: if $A_{0,N_0N_0}^{\mathsf T}h=0$, extend $h$ by $0$ on $T_0$; then $h$ is harmonic at every nonterminal complex for the jump chain of the original reaction graph, and since every nonterminal complex has a path to $T_0$, the maximum principle forces $h=0$.

Every steady state satisfies $A_\kappa\Psi(z)\in\ker Y\cap I$. Put $d=A_0\Psi(x^*)\in\ker Y\cap I$. If $d=0$, then $x^*$ would be a positive complex-balanced steady state of the original system, which forces weak reversibility \cite{Hor72}; this is impossible because $u$ is nonterminal. Since $\dim(\ker Y\cap I)=1$, there is $\eta\in\R$ with $A_0\Psi(z)+\eps A_1\Psi(z)=\eta d$. Restricting to $N_0$ and applying $A_{0,N_0N_0}^{-1}$ gives
\[
\Psi_{N_0}(z)=\eta\Psi_{N_0}(x^*)-\eps A_{0,N_0N_0}^{-1}\bigl(A_1\Psi(z)\bigr)_{N_0}.
\]
Take the $v$-entry minus $(a^*)^k$ times the $u$-entry. Because $(x^*)^v=(a^*)^k(x^*)^u$, the terms with $\eta$ cancel, and the right-hand side is $\eps$ times a fixed linear combination of the monomials $z^y$. Dividing by $z^u>0$ gives \eqref{eq:identity}. Finally $|z_i^k-(a^*)^k|=|z_i-a^*|\sum_{j=0}^{k-1}z_i^j(a^*)^{k-1-j}\ge(a^*)^{k-1}|z_i-a^*|$.
\end{proof}

\begin{corollary}\label{cor:lower}
Suppose that along a ray $c=\lambda c_0$, $\lambda\ge\lambda_1$, all positive steady states of the completion satisfy $\sum_{\gamma_y\ne0}z^{y-u}\le K\lambda^m$ for all small $\eps$, with $K,m>0$ fixed. Then there is $A>0$ with $\Lambda_\delta(\eps)\ge A\eps^{-1/m}$ for all small $\eps$.
\end{corollary}

\begin{proof}
By \eqref{eq:identitybound}, $|z_i-a^*|\le\delta a^*$ whenever $\eps K'\lambda^m\le\delta a^*$, where $K'=K\max_y|\gamma_y|/(a^*)^{k-1}$.
\end{proof}

A sufficient condition is a two-sided polynomial bound on the concentrations: if $L^{-1}\lambda^{-\beta}\le z_j\le L\lambda^\alpha$ for all $j$ and all such $z$, one can take $m=\max_{\gamma_y\ne0}\sum_j\bigl[\alpha(y_j-u_j)_++\beta(u_j-y_j)_+\bigr]$. Strictly positive conservation laws give the upper bounds. The next theorem shows that the lower bounds can fail at a fixed total.

\subsection{Further steady states}

\begin{theorem}\label{thm:extra}
Consider the network
\[
2B+C\to A+2C,\qquad A+2B+C\to4B,\qquad B\rightleftarrows2A
\]
with all rate constants $1$, completed with rate constant $\eps$ on the reverses of the first two reactions. It has deficiency one, the complexes $2B+C$ and $A+2B+C$ are nonterminal and differ only in $A$, and the original system has nontrivial ACR with $a^*=1$; its feasible totals are $T=a+2b+3c>3$. For every fixed $T>3$ and all sufficiently small $\eps>0$, the completion has positive steady states in the class $T$ whose $a$-coordinates converge, as $\eps\to0$, to $0$, to $1$ and to
\[
A_T=\frac{\sqrt{1+8T}-1}{4}>1.
\]
In particular, for every $T>3$ and $\delta<1$, the total $T$ is not admissible at small $\eps$, and no lower bound of the form of Corollary~\ref{cor:lower} holds on any ray.
\end{theorem}

\begin{proof}
There are six complexes and three linkage classes, and $S$ is spanned by $v=(1,-2,1)$ and $w=(2,-1,0)$, so the deficiency is $6-3-2=1$. The vector $(1,2,3)$ is orthogonal to $S$ and has positive first entry, so $e_A\notin S$. With concentrations $a,b,c$, the right-hand side of the completed system is $f\,v+g\,w$ with
\[
f=b^2c(1-a)+\eps(b^4-ac^2),\qquad g=b-a^2.
\]
Since $v,w$ are independent, positive steady states are given by $b=a^2$ and $f=0$. At $\eps=0$ positivity forces $a=1$, $b=1$, $c=(T-3)/3$, so the feasible totals are $T>3$.

Fix $T>3$. On the class, $c=c(a)=(T-a-2a^2)/3$, which is positive exactly for $0<a<A_T$. Dividing $f$ by $a$ gives
\[
F_\eps(a)=a^3c(a)(1-a)+\eps\bigl(a^7-c(a)^2\bigr).
\]
We have $F_\eps(0)<0$ and $F_\eps(A_T)>0$. For $0<l<1<h<A_T$ and small $\eps$, $F_\eps(l)>0$ and $F_\eps(h)<0$. The intermediate value theorem gives roots in $(0,l)$, $(l,h)$ and $(h,A_T)$. Letting $l\downarrow0$, $h\uparrow A_T$, and separately $l\uparrow1$, $h\downarrow1$, gives the three limits. Each root gives a positive steady state $(a,a^2,c(a))$.
\end{proof}

\begin{remark}\label{rem:saddle}
In this network the steady state at $a^*$ is unstable already at $\eps=0$. In the coordinates $x=x^\circ+pv+qw$ on the class through $x^\circ=(1,1,c)$, the linearization of $\dot p=f$, $\dot q=g$ at $\eps=0$ is
\[
\begin{pmatrix}\dot p\\ \dot q\end{pmatrix}=\begin{pmatrix}-c&-2c\\-4&-5\end{pmatrix}\begin{pmatrix}p\\ q\end{pmatrix},
\]
with determinant $-3c<0$. The steady state is therefore a saddle in every class $T>3$. Theorem~\ref{thm:extra} rules out a bound on all positive steady states; whether stable steady states of a completion always satisfy $|z_i-a^*|=O(\eps)$ on compact sets of totals is open.
\end{remark}

\subsection{An infinite window}

\begin{theorem}\label{thm:infinite}
Consider species $A,B,Y,C$ and the network
\[
B\to A,\qquad A+B\to2B,\qquad A+Y\rightleftarrows C
\]
with all rate constants $1$, completed with rate constant $\eps$ on the reverses of the first two reactions. The original system has nontrivial ACR in $A$ with $a^*=1$, and $T=a+b+c$, $U=y+c$ are conserved. For every $\eps>0$ every positive compatibility class contains exactly one positive steady state, and along the ray $(T,U)=\lambda(11,21)$, $\lambda\ge4$, it satisfies
\[
1\le a<\tfrac{11}{10},\qquad a-1\le11\eps\lambda.
\]
Hence $\Lambda_{1/10}(\eps)=\infty$ for every $\eps>0$.
\end{theorem}

\begin{proof}
The network has six complexes, three linkage classes and $\dim S=2$, so its deficiency is $1$; $B$ and $A+B$ are nonterminal and differ only in $A$. The steady-state equations are
\[
a=a_\eps(b):=\frac{b(1+\eps b)}{\eps+b},\qquad c=ay,\qquad c=\frac{aU}{1+a}.
\]
At $\eps=0$, $a=1$ and $c=U/2$, so $\cC=\{U>0,\ T>1+U/2\}$, which contains $\lambda(11,21)$ for $\lambda>2$. For $\eps>0$, $a_\eps$ increases strictly from $0$ to $\infty$, so $T=a_\eps(b)+b+Ua_\eps(b)/(1+a_\eps(b))$ increases strictly from $0$ to $\infty$ in $b$, and every class has exactly one positive steady state. Since $a_\eps(1)=1$ and the total needed at $b=1$ is $2+21\lambda/2\le11\lambda$ for $\lambda\ge4$, we get $b\ge1$ and $a\ge1$. From $c<T$, $a/(1+a)<T/U=11/21$, that is $a<11/10$. Finally \eqref{eq:aofb} with $\kappa_1=\kappa_2=\mu_1=\mu_2=1$ gives $a-1=\eps(b^2-a)/b\le\eps b\le11\eps\lambda$.
\end{proof}

The bound complex $C$ absorbs the growing totals. For any $0<\delta<1$ the same argument applies to rays $(T,U)=\lambda(t,u)$ with $1/2<t/u<(1+\delta)/(2+\delta)$ and $\lambda$ large, and gives $1\le a<t/(u-t)<1+\delta$. Changing the ratio $T/U$ changes the limit of $a$, in accordance with \cite{PDZ2}. As $\lambda\to\infty$ at fixed $\eps$, $a$ tends to $t/(u-t)$, which is asymptotic robustness in the sense of \cite{HRC25}.
\section{Rational exponents}\label{sec:exponents}

\subsection{Windows are eventually rational powers}

The next result does not use the Shinar--Feinberg structure, nor even ACR in the strict sense: $a^*$ may be any positive number and the rate constants any polynomials in $\eps$ that are positive for small $\eps>0$.

\begin{theorem}\label{thm:rational}
Fix a mass-action network whose rate constants are polynomials in $\eps$, positive for small $\eps>0$, together with $i$, $a^*>0$, $\delta\in(0,1)$, $c_0$ and $\lambda_1$ as in Definition~\ref{def:window}. There is $\eps_0>0$ such that on $(0,\eps_0)$ the ray has no window for every $\eps$, a finite window for every $\eps$, or an infinite window for every $\eps$. In the finite case $\Lambda_\delta(\eps)$ has a limit in $[\lambda_1,\infty]$ as $\eps\downarrow0$, and if the limit is $\infty$ there are $K>0$ and $\gamma\in\Q_{>0}$ with
\[
\Lambda_\delta(\eps)=K\eps^{-\gamma}\bigl(1+o(1)\bigr)\qquad(\eps\downarrow0).
\]
\end{theorem}

\begin{proof}
Let $\mathrm{Adm}(\eps,\lambda)$ be the statement that every $z\in\R^n_{>0}$ with $YA_{\kappa(\eps)}\Psi(z)=0$ and $Wz=\lambda c_0$ satisfies $(1-\delta)a^*\le z_i\le(1+\delta)a^*$. It is a first-order formula over the ordered field $\R$ with polynomial atoms, so by the Tarski--Seidenberg theorem the set $\{(\eps,\lambda):\mathrm{Adm}(\eps,\lambda)\}$ is semialgebraic \cite{BCR98,BPR06}. So are the sets of $\eps>0$ for which the ray has no window, a finite window or an infinite window, since each is defined by a first-order formula in $\mathrm{Adm}$. A semialgebraic subset of $\R$ is a finite union of points and intervals, so one of the three sets contains an interval $(0,\eps_0)$.

In the finite case, $\eps\mapsto\Lambda_\delta(\eps)$ is a function on $(0,\eps_0)$ whose graph is defined by a first-order formula, hence a semialgebraic function of one variable. Such a function is given near $0$ by a convergent Puiseux series: there are $q\in\N_{>0}$, $j_0\in\Z$ and real $c_j$ with $c_{j_0}\ne0$ such that $\Lambda_\delta(\eps)=\sum_{j\ge j_0}c_j\eps^{j/q}$ for small $\eps>0$ \cite{BCR98,vdD98}. Hence $\Lambda_\delta(\eps)$ has a limit in $[\lambda_1,\infty]$, and the limit is $\infty$ exactly when $j_0<0$; then $c_{j_0}>0$ and the statement holds with $K=c_{j_0}$ and $\gamma=-j_0/q$.
\end{proof}

When all data are real algebraic numbers, quantifier elimination decides the type of the ray, and $\gamma$ and $K$ can be read from the Newton polygon of a polynomial relation satisfied by $(\eps,\Lambda_\delta(\eps))$; $K$ is then real algebraic. Theorem~\ref{thm:rational} separates two questions: whether a ray has a finite window that diverges, which Theorems~\ref{thm:extra} and~\ref{thm:infinite} show can fail in both directions, and the form of the law when it does, which is always a rational power.

\subsection{Every positive rational exponent occurs}

\begin{theorem}\label{thm:realize}
Let $k,m\in\N_{>0}$ and consider species $A,B,Y,C$ and the network
\[
kB\to kA,\qquad kA+kB\to2kB,\qquad A+mY\rightleftarrows C
\]
with all rate constants $1$, completed with rate constant $\eps$ on the reverses of the first two reactions. The original system has deficiency one and nontrivial ACR in $A$ with $a^*=1$. Let $T=a+b+c$ and $U=y+mc$, and take the ray $(T,U)=\lambda(1,m)$ with $\lambda_1=2+(2m)^m$. For every $\eps>0$ the steady state on the ray is unique, and for every $0<\delta<1$
\[
\Lambda_\delta(\eps)\sim K_{k,m,\delta}\,\eps^{-m/k},\qquad
K_{k,m,\delta}=\begin{cases}(2+\delta)D,&m=1,\\(1+\delta)m^mD^m,&m>1,\end{cases}\qquad D=\bigl((1+\delta)^k-1\bigr)^{1/k}.
\]
\end{theorem}

\begin{proof}
There are six complexes, three linkage classes and $\dim S=2$, so the deficiency is $1$. The complexes $kB$ and $kA+kB$ are nonterminal and differ by $ke_A$, and $T$ contains $a$, so $e_A\notin S$. The steady-state equations are
\[
a^k=\frac{b^k(1+\eps b^k)}{\eps+b^k},\qquad c=ay^m.
\]
At $\eps=0$, $a=1$. On the ray, $U=mT$ gives $y=m(a+b)$, so
\begin{equation}\label{eq:lambdab}
\lambda=a+b+a\bigl[m(a+b)\bigr]^m.
\end{equation}
At $\eps=0$ the feasible totals are $U>0$, $T>1+y^m$ with $y+my^m=U$, an open set; at $b=1$ one gets $\lambda=\lambda_1$, so $\lambda c_0$ is in the interior of $\cC$ for $\lambda\ge\lambda_1$.

For $\eps>0$, with $s=b^k$ the derivative of $s(1+\eps s)/(\eps+s)$ has numerator $\eps+2\eps^2s+\eps s^2>0$, so $a$ increases strictly with $b$, and by \eqref{eq:lambdab} so does $\lambda$, from $0$ to $\infty$. Thus the steady state on the ray is unique and $a$ increases with $\lambda$. At $b=1$, $a=1$ and $\lambda=\lambda_1$, so the window is the $\lambda$ at which $a=1+\delta$. With $\eta=(1+\delta)^k-1$, the corresponding $s=b_+^k$ solves $\eps s^2-\eta s-\eps(1+\delta)^k=0$, so $\eta\le\eps s\le\eta+\eps^2(1+\delta)^k/\eta$ and $b_+\sim D\eps^{-1/k}$. Substituting $a=1+\delta$ and $b=b_+$ in \eqref{eq:lambdab} gives the asymptotics.
\end{proof}

The denominator $k$ comes from the reverse reaction that breaks ACR, and the numerator $m$ from the stoichiometry of the binding step that absorbs the conserved total $U$. With $k=m=1$ all complexes are at most bimolecular and $\gamma=1$. Taking $k=2,m=1$ gives $\gamma=1/2$, and $k=2,m=3$ gives $\gamma=3/2$. Which exponents occur in networks with at most bimolecular complexes is open. For $k=m=1$ the network is the one of Theorem~\ref{thm:infinite}: with the same rate constants, the ray $\lambda(1,1)$ has a finite window and the ray $\lambda(11,21)$ an infinite one.
\section{The EnvZ--OmpR model}\label{sec:envz}

Shinar and Feinberg model the EnvZ--OmpR system by
\[
XD\rightleftarrows X\rightleftarrows XT\to Xp,\qquad Xp+Y\rightleftarrows XpY\to X+Yp,\qquad XD+Yp\rightleftarrows XDYp\to XD+Y,
\]
where $X$ is the histidine kinase EnvZ, $D$ and $T$ denote bound ADP and ATP, $Y$ is OmpR and $Yp$ is phosphorylated OmpR \cite{SF10}. The network has deficiency one and ACR in $Yp$. We fix the rate constants
\[
XD\overset{1}{\underset{2}{\rightleftarrows}}X\overset{3/2}{\underset{1/2}{\rightleftarrows}}XT\overset{1}{\to}Xp,\quad
Xp+Y\overset{2}{\underset{1}{\rightleftarrows}}XpY\overset{1}{\to}X+Yp,\quad
XD+Yp\overset{1}{\underset{1/2}{\rightleftarrows}}XDYp\overset{1}{\to}XD+Y,
\]
and complete the three one-way steps with rate constant $\eps$. Write $d,x,t,p,y,u,q,v$ for the concentrations of $XD,X,XT,Xp,Y,XpY,Yp,XDYp$, and $E=d+x+t+p+u+v$, $U=y+u+q+v$ for the total amounts of EnvZ and OmpR. The seven net fluxes are
\[
r_0=d-2x,\ r_1=\tfrac32x-\tfrac12t,\ r_2=t-\eps p,\ r_3=2py-u,\ r_4=u-\eps xq,\ r_5=dq-\tfrac12v,\ r_6=v-\eps dy.
\]

\begin{theorem}\label{thm:envz}
For every $\eps>0$ and every $E,U>0$ the completed system has exactly one positive steady state with these totals. At $\eps=0$ positive steady states exist exactly when $E>0$ and $U>3/4$, and then $q=a^*=3/4$. Along the ray $(E,U)=\lambda(1,10)$ with any fixed $\lambda_1>3/40$, and for every $0<\delta<1$,
\begin{equation}\label{eq:envzlimit}
\lim_{\eps\downarrow0}\eps\Lambda_\delta(\eps)=\frac{s_*}{10-(1+s_*)/(3+s_*)},\qquad s_*=\tfrac32\delta.
\end{equation}
For $\delta=1/10$ the limit is $189/12140=0.0155683\ldots$.
\end{theorem}

\begin{proof}
The species balances are $\dot d=-r_0-r_5+r_6$, $\dot x=r_0-r_1+r_4$, $\dot t=r_1-r_2$, $\dot p=r_2-r_3$, $\dot y=-r_3+r_6$, $\dot u=r_3-r_4$, $\dot q=r_4-r_5$ and $\dot v=r_5-r_6$. At a steady state, the balances of $t,p,u,q,v$ give $r_1=\dots=r_6=:J$, and then the balance of $x$ gives $r_0=0$; conversely these relations give a steady state. Solving them in terms of $x,y$ and $R=p/x$, with $h_0=\eps/3+\eps^2/8$, gives $d=2x$, $t=x+\tfrac23\eps p$, $J=x-\tfrac13\eps p$, $u=J+\eps xq$, $v=J+2\eps xy$ and
\begin{equation}\label{eq:qR}
q(y)=\frac{y\bigl(\frac34+\frac{\eps y}{2}+\frac{\eps^2}{6}\bigr)}{y+h_0},\qquad R(y)=\frac{1+\frac{3\eps}{8}+\frac{\eps^2y}{4}}{y+h_0}.
\end{equation}
All reconstructed concentrations are positive, since
\[
\frac ux=\frac{y\bigl(1+\frac{3\eps}4+\frac{\eps^3}{12}+\frac{\eps^2y}{2}\bigr)}{y+h_0},\qquad
\frac vx=\frac{y\bigl(1+\frac{2\eps^2}{3}+\frac{\eps^3}{6}+2\eps y\bigr)}{y+h_0}.
\]
The totals become
\begin{equation}\label{eq:envztotals}
E=xD_X(y),\quad D_X=6+R+\eps q+2\eps y,\qquad U=y+q(y)+E\,H(y),\quad H=\frac{2-\frac23\eps R+\eps q+2\eps y}{D_X}.
\end{equation}
Multiplying numerator and denominator by $y+h_0$,
\[
H(y)=\frac{h_1y+h_2y^2}{d_0+d_1y+h_2y^2},
\]
with $h_1=2+\tfrac34\eps+2\eps h_0$, $h_2=2\eps+\tfrac12\eps^2$, $d_0=1+\tfrac38\eps+6h_0$ and $d_1=h_1+4+\tfrac14\eps^2+\tfrac16\eps^3$. The derivative of $H$ has numerator $h_1d_0+2h_2d_0y+h_2(d_1-h_1)y^2>0$, so $H$ increases strictly and $0<H<1$. Writing $q=y(\alpha+\beta y)/(y+h_0)$ with $\alpha,\beta>0$, the derivative of $q$ has numerator $\alpha h_0+2\beta h_0y+\beta y^2>0$. Hence, for fixed $E$, the right-hand side of the second equation in \eqref{eq:envztotals} increases strictly from $0$ to $\infty$ in $y$, which determines $y$, then $x=E/D_X(y)$, and the whole steady state, uniquely. At $\eps=0$, $q=3/4$, $R=1/y$ and $H=2/(6+1/y)$, and $U=y+\frac34+EH(y)$ increases from $3/4$ to $\infty$.

Along $(E,U)=\lambda(1,10)$, \eqref{eq:envztotals} gives
\[
\lambda=\lambda_\eps(y)=\frac{y+q(y)}{10-H(y)},
\]
which increases strictly in $y$, and $q$ increases strictly in $y$. So $q$ increases strictly along the ray. For fixed $\lambda_1>3/40$, the steady state at $\lambda_1$ has $q\to3/4$ as $\eps\to0$, by monotonicity and the pointwise limits at $\eps=0$; so the window is $\lambda_\eps(y_+)$, where $q(y_+)=(1+\delta)\frac34$. Substituting $y=s/\eps$ in \eqref{eq:qR} and \eqref{eq:envztotals} gives $q\to\frac34+\frac s2$ and $H\to(1+s)/(3+s)$ as $\eps\to0$, uniformly for $s$ in compact subsets of $(0,\infty)$. Hence $\eps y_+\to s_*=\frac32\delta$, and $\eps\lambda_\eps(y_+)\to s_*/(10-(1+s_*)/(3+s_*))$.
\end{proof}

More generally, if $\eps\lambda\to S>0$ then $\eps y\to z$, the positive root of $z^2+(3-9S)z-29S=0$, and $q/a^*\to1+\frac23z$. For small $S$, $q/a^*-1\sim\frac{58}{9}S$; for large $S$, $q/a^*\sim6S$. Exact enclosures of the window give $\eps\Lambda_{0.1}(\eps)=0.016454\ldots$, $0.015653\ldots$ and $0.015576\ldots$ for $\eps=10^{-2},10^{-3},10^{-4}$, and a direct numerical solution of the eight-species system agrees with these values to ten digits.
\section{The stochastic model of the minimal network}\label{sec:stochastic}

Consider the completed network of Section~\ref{sec:minimal} with stochastic mass-action kinetics at fixed volume. On the class $A+B=T$, $T\in\N_{>0}$, the copy number $b$ of $B$ is a birth--death chain on $\{0,\dots,T\}$ with rates
\begin{equation}\label{eq:bdrates}
\lambda_b=(T-b)(\eps\mu_1+\kappa_2b)\quad(b\to b+1),\qquad\nu_b=b\bigl(\kappa_1+\eps\mu_2(b-1)\bigr)\quad(b\to b-1).
\end{equation}
For $\eps>0$ the chain is irreducible on this finite set, and its stationary distribution $\pi=\pi_{T,\eps}$ satisfies $\pi(b+1)/\pi(b)=\lambda_b/\nu_{b+1}$. Without reverse reactions, $\lambda_0=0$ and $b=0$ is absorbing \cite{AEJ14}. With them, $b=0$ is left through $A\to B$ after an exponential time with mean $1/(\eps\mu_1T)$.

Let $J=\{j\in\Z_{\ge0}:(1-\delta)a^*\le j\le(1+\delta)a^*\}$, assumed nonempty, and for $s\ge0$ let
\[
\theta(s)=\frac{\kappa_1+\mu_2s}{\kappa_2},\qquad H(s)=\P\bigl(\Pois(\theta(s))\in J\bigr),\qquad C_T=\frac{\mu_1}{\kappa_1}(T-1)!\Bigl(\frac{\kappa_2}{\kappa_1}\Bigr)^{T-1}.
\]
Note that $\theta(0)=a^*$ and $\log C_T=T\log T+O(T)$.

\begin{theorem}\label{thm:stochastic}
\begin{enumerate}[label=\textup{(\alph*)},leftmargin=2em]
\item For fixed $T$, $\pi_{T,\eps}(B=0)\to1$ as $\eps\downarrow0$.
\item Let $T\to\infty$ and $\eps=\eps_T>0$.
\begin{enumerate}[label=\textup{(\roman*)},leftmargin=2em]
\item If $\eps C_T\to u\in[0,\infty)$, then $\pi(B=0)\to1/(1+ue^{a^*})$ and $\pi(A\in J)\to H(0)\,ue^{a^*}/(1+ue^{a^*})$.
\item If $\eps T\to s\in(0,\infty)$, or if $\eps T\to0$ and $\eps C_T\to\infty$ (in which case put $s=0$), then $\pi(B=0)\to0$ and $\pi(A\in J)\to H(s)$.
\item If $\eps T\to\infty$, then $\pi(A\in J)\to0$.
\end{enumerate}
\item Fix $0<p_0<H(0)$. For all large $T$ the set $\{\eps>0:\pi_{T,\eps}(A\in J)\ge p_0\}$ is nonempty and compact; let $\eps_{\min}(T)$ and $\eps_{\max}(T)$ be its least and largest elements. Then
\[
C_T\,\eps_{\min}(T)\to r_-=\frac{p_0}{e^{a^*}(H(0)-p_0)},\qquad T\,\eps_{\max}(T)\to s_+,
\]
where $s_+>0$ is the unique solution of $H(s_+)=p_0$. Moreover, for every $A_0>r_-$ there is $B_0>0$ such that $\pi_{T,\eps}(A\in J)\ge p_0$ for all $\eps\in[A_0/C_T,B_0/T]$ and all large $T$.
\end{enumerate}
\end{theorem}

\begin{proof}
(a) For fixed $T$, $\pi(1)/\pi(0)=\eps\mu_1T/\kappa_1$, and the ratios $\pi(b+1)/\pi(b)$, $b\ge1$, have finite limits as $\eps\to0$. Hence $\pi(b)/\pi(0)=O(\eps)$ for $b\ge1$.

(b) Index the active states $b\ge1$ by $a=T-b\in\{0,\dots,T-1\}$. For $0\le a\le T-2$,
\begin{equation}\label{eq:aratio}
\frac{\pi(A=a+1)}{\pi(A=a)}=\frac{(T-a)\bigl(\kappa_1+\eps\mu_2(T-a-1)\bigr)}{(a+1)\bigl(\eps\mu_1+\kappa_2(T-a-1)\bigr)}.
\end{equation}
If $\eps T\to s<\infty$, the right-hand side tends to $\theta(s)/(a+1)$ for each fixed $a$, and if $\eps T\le M$ it is at most $2\theta(M)/(a+1)$, because $T-a\le2(T-a-1)$. By dominated convergence, $\sum_{a=0}^{T-1}\pi(A=a)/\pi(A=0)\to e^{\theta(s)}$ and the conditional law of $A$ given $B\ge1$ tends to $\Pois(\theta(s))$. Multiplying the ratios $\pi(b+1)/\pi(b)$ from $b=0$ to $b=T-1$ gives
\begin{equation}\label{eq:product}
\frac{\pi(A=0)}{\pi(B=0)}=\eps C_T\prod_{b=1}^{T-1}\frac{1+\eps\mu_1/(\kappa_2b)}{1+\eps\mu_2b/\kappa_1}.
\end{equation}
The logarithm of the numerator product is at most $\eps\mu_1(1+\log T)/\kappa_2$ and that of the denominator product at most $\eps\mu_2T^2/\kappa_1$.

In case (i), $\eps\le2u'/C_T$ for some $u'$ and large $T$, so $\eps T^2\to0$ and \eqref{eq:product} tends to $u$. Since $T\notin J$ for large $T$, $\pi(B=0)=\bigl(1+\tfrac{\pi(A=0)}{\pi(B=0)}\sum_a\tfrac{\pi(A=a)}{\pi(A=0)}\bigr)^{-1}\to(1+ue^{a^*})^{-1}$, and $\pi(A\in J)=(1-\pi(B=0))\,\P(A\in J\mid B\ge1)$ gives the second limit.

In case (ii), \eqref{eq:product} tends to $\infty$: if $\eps\le T^{-2}$ the correction factor is bounded below and $\eps C_T\to\infty$; if $\eps>T^{-2}$, then $\log(\eps C_T)\ge T\log T-O(T)$ while the correction is $\exp(-O(T))$ because $\eps T$ is bounded. Hence $\pi(B=0)\to0$ and $\pi(A\in J)\to H(s)$.

In case (iii), for each fixed $a$ the ratio \eqref{eq:aratio} is at least $c_a\eps T^2/(\eps+T)$ for large $T$, which tends to $\infty$. With $J\subset[0,U_J]$, $\pi(A\in J)\le\sum_{a\in J}\pi(A=a)/\pi(A=U_J+1)\to0$.

(c) Write $J=[L,U_J]\cap\Z$. Differentiating term by term, $\frac{d}{d\theta}\P(\Pois(\theta)\in J)=\P(\Pois(\theta)=L-1)-\P(\Pois(\theta)=U_J)$, and the ratio of the two probabilities is a constant times $\theta^{L-1-U_J}$, which decreases strictly. So $H$ first increases and then decreases, or only decreases, and $H(s)\to0$ as $s\to\infty$. Since $H(0)>p_0$, there is exactly one $s_+>0$ with $H(s_+)=p_0$, and $H>p_0$ on $[0,s_+)$.

For fixed $T$, $\pi_{T,\eps}(A\in J)$ is continuous in $\eps$ and tends to $\mathbf 1[T\in J]=0$ as $\eps\to0$ for large $T$, so the set in (c) is closed and bounded away from $0$. It is bounded above for large $T$ by (iii), and nonempty by (ii). For $u>r_-$, (i) gives $\pi_{T,u/C_T}(A\in J)\to H(0)ue^{a^*}/(1+ue^{a^*})>p_0$, so $\limsup C_T\eps_{\min}\le r_-$; along a subsequence with $C_T\eps_{\min}\to u'<r_-$, (i) gives a limit below $p_0$, a contradiction. For $s<s_+$, (ii) gives $\pi_{T,s/T}(A\in J)\to H(s)>p_0$, so $\liminf T\eps_{\max}\ge s_+$; a subsequence with $T\eps_{\max}\to s'\in(s_+,\infty)$ contradicts (ii), and one with $T\eps_{\max}\to\infty$ contradicts (iii).

For the last statement choose $B_0>0$ with $H>p_0$ on $[0,B_0]$. If $\eps_T\in[A_0/C_T,B_0/T]$ fails along a subsequence, pass to a further subsequence with $\eps_TT\to s\in[0,B_0]$ and $\eps_TC_T\to u\in[A_0,\infty]$. If $s>0$, or if $s=0$ and $u=\infty$, (ii) gives a limit $H(s)>p_0$; if $u<\infty$, (i) gives a limit $H(0)ue^{a^*}/(1+ue^{a^*})>p_0$. Either way we reach a contradiction.
\end{proof}

Thus at fixed volume the admissible reverse rates widen from a narrow range at small $T$ to $[\,e^{-T\log T+O(T)},\ O(1/T)\,]$ at large $T$. For $\kappa_1=\mu_1=\mu_2=1$, $\kappa_2=1/10$ and $J=\{8,\dots,12\}$, exact rational computation gives $\pi(A\in J)=0.4043\ldots$ and $\pi(B=0)=0.0946\ldots$ at $T=20$, $\eps=9/500$; $\pi(B=0)=0.1513\ldots$ at $\eps=10^{-2}$ and $0.9413\ldots$ at $\eps=10^{-4}$; and at $T=40$, $\pi(A\in J)=0.5638\ldots$ at $\eps=10^{-4}$ and $0.5551\ldots$ at $\eps=10^{-10}$. Here $H(0)=0.5714\ldots$.
\section{Exact computations and open problems}\label{sec:remarks}

\subsection{Exact computations}
The numerical values in this paper were computed in exact rational arithmetic. Roots of monotone functions were enclosed by $80$ rational bisection steps, and existence of the steady states in Theorem~\ref{thm:extra} was certified by sign changes at rational points. Decimal values are rounded outward. Table~\ref{tab:exact} lists representative values. Independently, the steady states of Theorems~\ref{thm:extra}, \ref{thm:infinite} and~\ref{thm:realize} and the window of Theorem~\ref{thm:envz} were recomputed by integrating the full mass-action equations, and the reduction formulas of Section~\ref{sec:envz} were checked symbolically. The scripts are available from the authors.

\begin{table}[ht]
\centering
\caption{Representative exact enclosures.}\label{tab:exact}
\begin{tabular}{@{}ll@{}}
\toprule
Statement and parameters & Value\\
\midrule
Theorem~\ref{thm:extra}, $T=10$, $\eps=10^{-6}$ & $a\in[0.015005751,0.015005752]$\\
 & $a\in[0.999998095,0.999998096]$\\
 & $a\in[1.999994666,1.999994667]$\\
Theorem~\ref{thm:infinite}, $\eps=1/10$, $\lambda=10^4$ & $a\in[1.099942012,1.099942013]$\\
Theorem~\ref{thm:infinite}, $\eps=10^{-4}$, $\lambda=10^4$ & $a\in[1.082743971,1.082743972]$\\
Theorem~\ref{thm:realize}, $k=2,m=1$, $\eps=10^{-4}$ & $\Lambda_{0.1}\in[98.544102,98.544103]$\\
Theorem~\ref{thm:realize}, $k=1,m=2$, $\eps=10^{-4}$ & $\Lambda_{0.1}\in[4410696.115742,4410696.115743]$\\
Theorem~\ref{thm:realize}, $k=3,m=2$, $\eps=10^{-4}$ & $\Lambda_{0.1}\in[1142.836701,1142.836702]$\\
Theorem~\ref{thm:envz}, $\eps=10^{-4}$ & $\Lambda_{0.1}\in[155.768860775,155.768860776]$\\
Theorem~\ref{thm:stochastic}, $T=40$, $\eps=10^{-10}$ & $\pi(A\in J)\in[0.555062333,0.555062334]$\\
\bottomrule
\end{tabular}
\end{table}

\subsection{Open problems}
\begin{enumerate}[leftmargin=2em]
\item \emph{Stable steady states.} In Theorem~\ref{thm:extra} the extra steady states coexist with a saddle at $a^*$. Under the Shinar--Feinberg hypotheses, do the stable positive steady states of a completion satisfy $|z_i-a^*|=O(\eps)$ uniformly on compact sets of totals?
\item \emph{Which rays have finite windows.} Theorems~\ref{thm:infinite} and~\ref{thm:realize} show that the same network can have finite and infinite windows on different rays. A criterion in terms of the reaction graph, the ray and the tolerance is not known.
\item \emph{Bimolecular networks.} Which exponents $\gamma$ occur when all complexes have total stoichiometry at most two?
\item \emph{Stochastic windows in general.} For the class of conservative ACR networks of \cite{AEJ14}, describe the reverse rates that keep a fixed probability of the band. The birth--death formula \eqref{eq:product} has no direct analogue in higher dimension.
\item \emph{Formal verification.} The main theorem of \cite{PDZ2} has been checked in Lean~4. The results of this paper have not been formalised.
\end{enumerate}

\subsection*{Statement on the use of AI tools}
In accordance with arXiv's policy on generative AI tools, we report that large language models were used substantially in this work. Working from a problem statement prepared by the authors, a model developed by OpenAI (GPT-6.2) produced first drafts of the proofs of Theorems~\ref{thm:identity}, \ref{thm:extra}, \ref{thm:infinite}, \ref{thm:rational}, \ref{thm:realize}, \ref{thm:envz} and~\ref{thm:stochastic}, together with scripts for the exact computations of Section~\ref{sec:remarks}. A model developed by Anthropic (Claude) was used to recompute the examples independently, to check the reduction of Section~\ref{sec:envz} symbolically, and to draft the text. The authors reviewed, revised and checked these arguments. The results of this paper have not been formally verified. AI tools are not authors of this paper. The authors take full responsibility for its entire content, including any errors.

\end{document}